\documentclass[sigconf]{acmart}
\AtBeginDocument{%
  }

\setcopyright{acmlicensed}
\copyrightyear{2027}
\acmYear{2027}
\setcopyright{cc}
\setcctype{by}
\acmConference[IUI '27]{32nd International Conference on Intelligent User Interfaces}{February 08--11, 2027}{Helsinki, Finland}
\acmBooktitle{32nd International Conference on Intelligent User Interfaces (IUI '27), February 08--11, 2027, Helsinki, Finland}
\acmDOI{10.1145/3817122.3872898}
\acmISBN{979-8-4007-2765-8/2027/02}

\begin{document}

\title{Right Tool for the Right Task: Detecting Emotive Deepfakes using Emotive Features}

\author{Magdalena Gołębiowska}
\email{magdalena.golebiowska@pwr.edu.pl}
\orcid{0000-0001-7507-6737}
\correspondingauthor
\affiliation{%
  \institution{Wroclaw University of Science and Technology}
  \city{Wroclaw}
  \country{Poland}
}

\author{Piotr Kawa}
\affiliation{%
  \institution{Wroclaw University of Science and Technology}
  \city{Wroclaw}
  \country{Poland,}
   \institution{Resemble AI}
  \city{Mountain View}
  \state{California}
  \country{USA}
  }
\email{piotr.kawa@pwr.edu.pl}
\orcid{0000-0002-2025-0547}

\author{Horia Cucu}
\affiliation{%
  \institution{POLITEHNICA Bucharest}
  \city{Bucharest}
  \country{Romania}
}
\email{horia.cucu@upb.ro}
\orcid{0000-0002-8711-3854}

\author{Nicolas Müller}
\affiliation{%
 \institution{Fraunhofer AISEC}
 \city{Munich}
 \country{Germany,}
 \institution{Resemble AI}
  \city{Mountain View}
  \state{California}
  \country{USA}}
\email{nicolas.mueller@aisec.fraunhofer.de}
\orcid{0000-0001-8189-3805}

\author{Piotr Syga}
\affiliation{%
  \institution{Wroclaw University of Science and Technology}
  \city{Wroclaw}
  \country{Poland}}
\email{piotr.syga@pwr.edu.pl}
\orcid{0000-0002-0266-5802}

\renewcommand{\shortauthors}{Gołębiowska et al.}

\begin{abstract}
Current speech synthesis methods create highly realistic speech, with some of the solutions offering generation of the emotionally expressive utterances. Such synthetic speech poses a challenge for speech-based intelligent user interfaces (IUIs), which increasingly rely on paralinguistic cues, including emotional state, to adapt their responses and interaction strategies. If these cues are artificially generated or manipulated, downstream IUI components may operate on misleading information. The detection of emotionally expressive speech deepfakes remains underexplored. In this work, we present a study of emotional variability in speech deepfake detection and propose a lightweight fusion architecture that integrates self-supervised learning speech representations with emotion-focused embeddings. Our method performs a single training stage and optimizes only a~fusion layer and a classification head on top of frozen encoders. 

On EmoSpoof-TTS, we achieve Equal Error Rate (EER) of 8.27\% using simple concatenation-based fusion. On EmoFake
co-attention fusion reduces EER to 1.59\% (En$\rightarrow$En), 0.53\% (Zh$\rightarrow$Zh), 2.52\% (Zh$\rightarrow$En), and 1.20\% (En$\rightarrow$Zh), demonstrating strong in-domain and cross-lingual robustness, outperforming prior state-of-the-art methods (Zh$\rightarrow$Zh) by 47.77\% relative EER reduction.
These results highlight emotion-aware fusion as an effective and scalable approach to emotive DFD, providing an authenticity layer for speech-based IUI systems.
\end{abstract}




\begin{teaserfigure}
\Description{The figure outlines the main contributions of the paper. The problem tackled is the sensitivity of human-speech deepfake detection (DFD) models to emotional variation. Conventional DFD systems perform poorly on emotion-rich datasets. For example, models that achieve an EER of 46.4\% on In The Wild see their error rate rise sharply to 89.60\% on the emotional deepfake dataset EmoSpoof-TTS. To address this, we introduce the EmoDFuse framework, which uses a lightweight fusion of an embedding from a speech SSL model and an embedding from an emotion encoder to improve DFD performance on emotional deepfakes. The approach requires training only 170k–182k parameters.}
 \includegraphics[width=\textwidth, trim={0 1cm 0 9.5cm},clip]{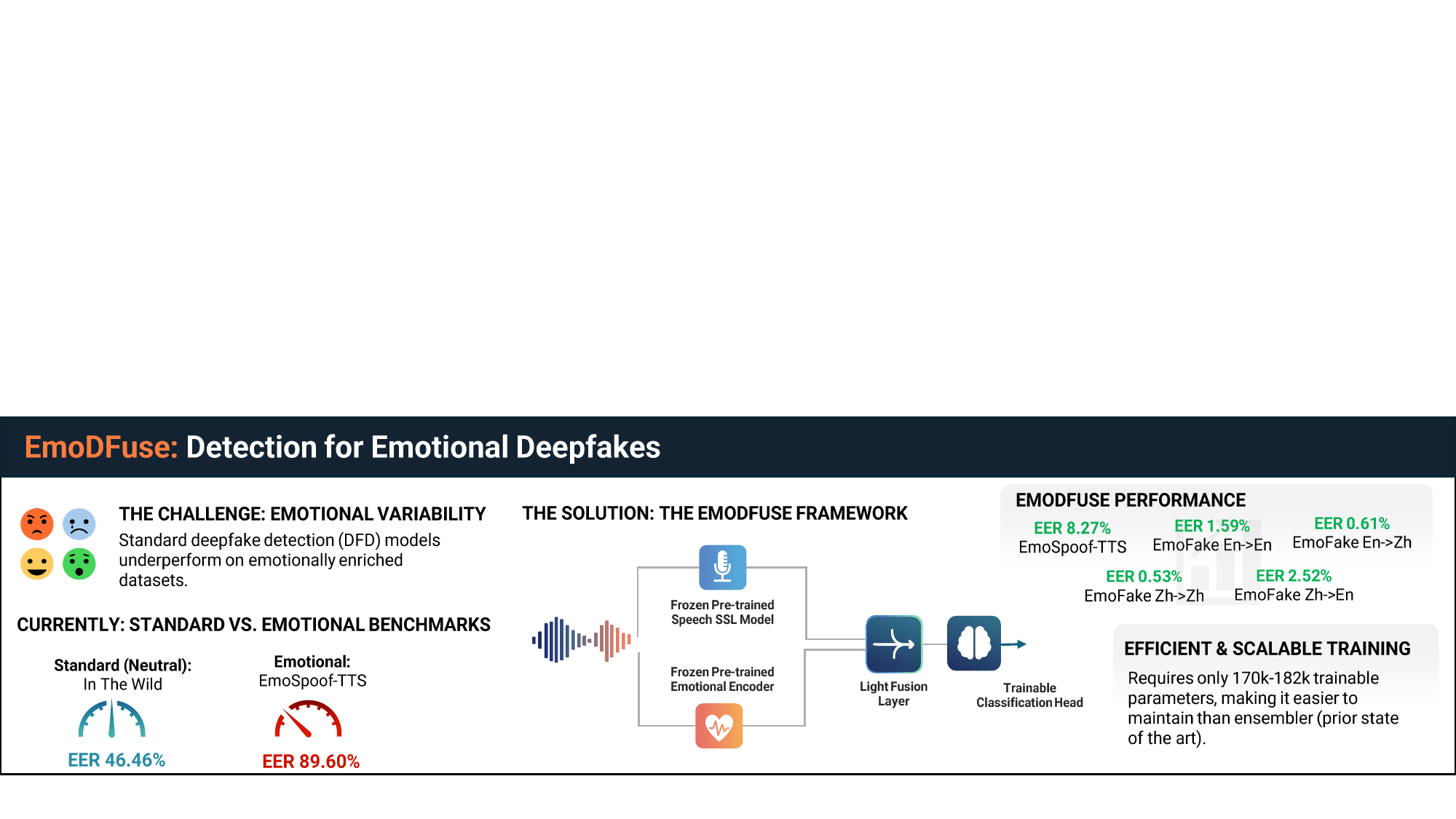}
  % \caption{Seattle Mariners at Spring Training, 2010.}
  % \Description{Enjoying the baseball game from the third-base seats. Ichiro Suzuki preparing to bat.}
  \label{fig:teaser}
\end{teaserfigure}

% \received{--}
% \received[revised]{--}
% \received[accepted]{--}

\maketitle

\section{Introduction}

In recent years, speech synthesis technologies have undergone rapid and substantial progress, driven by advances in neural architectures and large-scale training data. State-of-the-art solutions, including both open-source systems~\cite{chatterbox,xtts,qwen3-tts} and commercial SaaS platforms~\cite{resembleai,elevenlabs,gemini-tts}, now achieve high perceptual speech quality. These models support a wide range of languages, enable expressive and emotionally rich speech generation, and can replicate the vocal characteristics of the speaker from only a few seconds of reference audio~\cite{chatterbox,elevenlabs}.
% Neural text-to-speech and voice conversion systems have reached a level of realism that enables high-quality, speaker-adaptive, and emotionally expressive speech synthesis from limited reference data~\cite{zhang2023surveyaudiodiffusionmodels}.

While beneficial for accessibility and human–machine interaction, such technologies facilitate malicious speech deepfakes  (DF) used in impersonation, fraud, and disinformation\footnote{https://edition.cnn.com/2024/02/04/asia/deepfake-cfo-scam-hong-kong-intl-hnk\\https://www.biometricupdate.com/202601/deepfake-voice-fraud-dupes-swiss-businessman-into-transferring-millions\\\href{https://go.recordedfuture.com/hubfs/reports/ta-2024-0924.pdf}{https://go.recordedfuture.com/hubfs/reports/ta-2024-0924.pdf}}. The use of speech deepfakes also targets standard users, breaking two-factor authentication (2FA) or impersonating individuals during the recruitment process or during other online meetings\footnote{\href{https://www.resemble.ai/resources/h1-2026-deepfake-threat-report}{https://www.resemble.ai/resources/2025-deepfake-threat-report}}. This highly influences the feelings of security and trust of everyday internet users,

Consequently, robust speech deepfake detection (DFD) has become a critical research problem. Despite substantial advances in self-supervised speech representations~\cite{tak2022automatic} and artifact-driven anti-spoofing architectures~\cite{whisper-features}, most detection pipelines are developed and benchmarked predominantly on emotionally neutral speech~\cite{asvspoof5,mlaad}. This assumption is misaligned with real-world conditions, where emotive expressivity introduces substantial variability in pitch, prosody, articulation, and spectral dynamics. Emotional variability is known to degrade speaker verification performance due to increased intra-speaker variation~\cite{Pappagari2020XVectorsME, Gobiowska2025}, and similar effects can be expected in deepfake detection systems, particularly as modern generative models increasingly synthesize emotionally conditioned speech. Moreover, emotions are among the most natural and pervasive sources of variability in spoken communication, making robustness to emotional expression a prerequisite for deploying DFD systems in practical applications. If detection models implicitly rely on characteristics that are stable only in neutral speech, they may confuse genuine emotional variations with synthetic artifacts or, conversely, fail to detect high-quality emotive deepfakes. This issue is becoming increasingly important as state-of-the-art TTS and voice conversion systems explicitly model emotional prosody, enabling attackers to generate speech that is not only acoustically realistic but also emotionally persuasive. Evaluating DFD systems across diverse emotional conditions is therefore essential to understand their generalization capabilities and to ensure reliable performance in realistic, high-stakes scenarios such as voice authentication, media forensics, and fraud prevention.

Speech-based intelligent user interfaces (IUIs) increasingly rely on paralinguistic information, such as emotional state, speaking style, and affective cues, in addition to linguistic content~\cite{DELOPE20231, dc052e7b58e046f194d37d5965151b84}. Consequently, the authenticity of the speech signal becomes an important prerequisite for reliable interaction. Emotionally manipulated or synthesized speech can introduce artificial affective cues that may be interpreted by an IUI as genuine user states, potentially leading to inappropriate system responses. This is especially true for IUIs which adapt their interaction based on vocal emotion. For example, a voice-based mental health assistant uses vocal emotion recognition to estimate a user's emotional state and adapt its conversational strategy accordingly. The system may respond differently to users perceived angry or sad, potentially offering emotional support or recommending further assistance. An attacker could exploit this functionality by generating emotionally expressive speech that artificially conveys distress or reassurance. For instance, a synthetic utterance mimicking a distressed user could trigger unnecessary escalation or inappropriate recommendations, while artificially calm speech could cause the system to underestimate a user's distress. The IUI makes an inappropriate decision because it treats the artificial emotion as genuine.

Therefore, robust detection of emotive deepfakes can be regarded as an input-integrity layer for speech-based IUI systems, ensuring that downstream components such as emotion recognition, intent detection, and dialogue management operate on authentic speech signals. 

While there exist a line of research addressing more specific types of spoofed speech including partial spoofing~\cite{HAD,zhang24j_interspeech,10888070}, singing voice synthesis~\cite{singfake} or the influence of the multilingual contexts~\cite{mlaad,marek}, the existing work on emotive deepfakes is limited to only a small number of dedicated datasets and preliminary detection strategies~\cite{emo-spoof-tts,emofake,phukan-emodf}. Moreover, these solutions either reuse standard deepfake detectors without explicitly modeling emotional variability or rely on emotion-specific ensembles that require emotion recognition and multiple specialized classifiers making the training pipelines not robust and difficult to maintain~\cite{emo-spoof-tts}. 

\begin{figure*}[t!]
\Description{The figure presents the architecture of the EmoDFuse framework. Raw speech audio is processed by two seperate encoder branches: emotion SSL and speech SSL. The produced embeddings are fused with a fusion module. The fused embedding is then passed through a trainable classification head built from a fully connected layer with ReLU and a final fully connected layer which resized the output from the dimension of 128 to 1 (final spoof/bona-fide label).}
  \centering
  \includegraphics[scale=0.7, trim={0 0cm 4cm 0cm},clip]{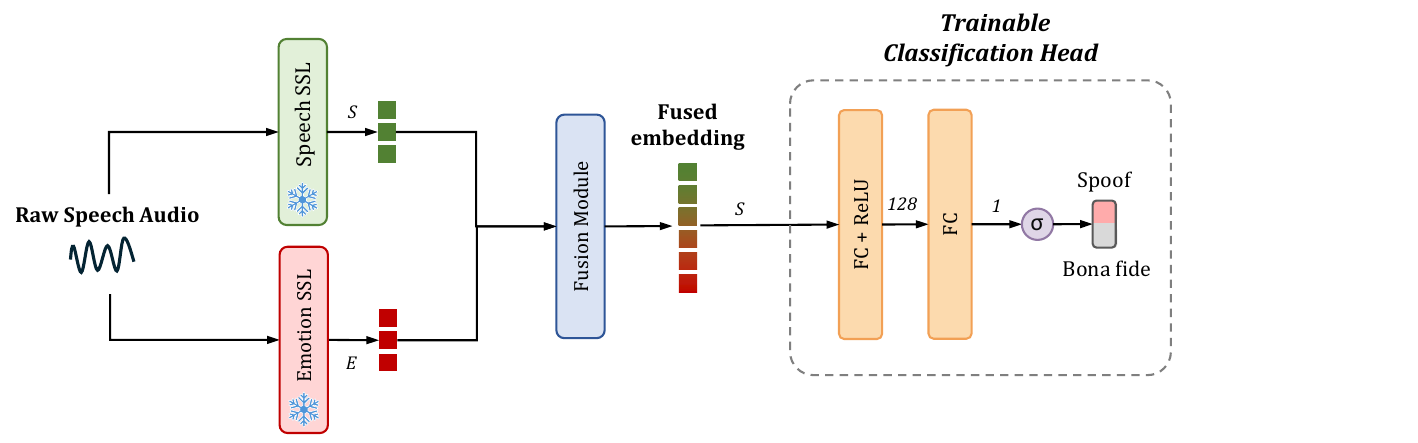}
  \caption{Overview of the proposed EmoDFuse framework. We augment commonly used self-supervised speech embeddings with emotion-focused representations. The resulting features DFD features of size $S$ and emotive features of size $E$ are combined using lightweight fusion strategies with the classification head (the only trainable component) operating on the fused embedding.}
  \label{fig:architecture}
\end{figure*}
% In this work, we conduct a systematic investigation of emotional variability in speech deepfake detection and propose a unified fusion-based architecture that integrates general self-supervised speech embeddings with emotion-sensitive representations. Our approach does not require specific emotion labels at inference time, avoids per-emotion sub-models or specific emotion recognition architectures, and performs only lightweight fine-tuning of the classification head on top of frozen foundation encoders. Through extensive evaluation on EmoFake~\cite{emofake} and EmoSpoof-TTS~\cite{emo-spoof-tts}, we demonstrate that emotion-aware feature fusion significantly improves robustness under both in-domain and cross-lingual conditions.
Based on previous findings on other voice-related task, speaker verification with emotive speech~\cite{Gobiowska2025}, in this work we explore a light-weight solution that directly works on emotional information. Introducing the information about the voiced emotion allows the system to properly adjust classification parameters to recognize real and synthetic prosodic features, in addition to differentiating between natural deviations and noise present from the synthetic generation of speech by TTS systems. We call this approach \textit{EmoDFuse}. Our contributions are threefold:
\begin{itemize}
    \item We perform a systematic study of emotional variability in speech deepfake detection, evaluating its effect on detection performance in both in-domain and cross-lingual settings.
    \item We propose a fusion-based architecture that integrates general self-supervised learning (SSL) embeddings with emotion-sensitive representations generated by a single emotion foundation model for the first time in DFD. Our approach does not require emotion labels at training or inference time, nor per-emotion sub-models.
    \item We evaluate our solution on EmoFake~\cite{emofake} and EmoSpoof-TTS~\cite{emo-spoof-tts}, outperforming prior state-of-the-art methods on EmoFake (Zh$\rightarrow$Zh, Zh$\rightarrow$En, En$\rightarrow$Zh), demonstrating that emotion-aware feature fusion improves robustness and generalization while relying only on a lightweight fusion architecture.
\end{itemize}
% Our contributions are threefold: (i) we explore how deepfake detector's performance degrades for emotional speech samples, (ii) we propose a lightweight speech deepfake detector based on embedding fusion and (iii) we show that this detector obtains state of the art performance on two standard datasets.
We show that emotional expression changes the distribution of legitimate speech characteristics, hence also deepfake evidence should be interpreted conditionally on emotional context. EmoDFuse provides this context through a frozen emotion representation without requiring emotion labels or emotion-specific detectors. Our contribution is the first task-specific integration of emotion-sensitive representations into speech deepfake detection. Unlike previous approaches, ours uses a single-stage architecture that requires no emotion labels, emotion-specific classifiers, or external Speech Emotion Recognition (SER) gating network.
% \textbf{===alternative===}

\section{Related Work}
\label{sec:relatedwork}

SSL models trained on large-scale speech data provide transferable representations for tasks like speech deepfake detection. Most modern DFD systems rely on SSL-based speech encoders, including Wav2Vec and its variants (e.g., Wav2Vec2.0~\cite{wav2vec2}, XLSR~\cite{Babu2021XLSRSC}, Wav2Vec-BERT~\cite{w2v-bert}), or Whisper-based features~\cite{whisper-features}. Combining multiple representation spaces improves robustness, especially against unseen attacks~\cite{attack-agnostic-dataset}.

% Despite broader benchmark diversity across generators, languages, and codecs~\cite{asvspoof5,mlaad,codecfake,codecfake+}, emotional speech remains scarce. Thus, robustness to expressive conditions is poorly understood, with only two datasets addressing it.

The growing diversity of speech synthesis methods stems not only from architectural differences, but also from increasing variability in generated content, including multilingual speech, expressive styles such as singing or whispering, and diverse emotional characteristics. This diversity exacerbates the generalization problem of deepfake detectors, which often exhibit significant performance degradation when evaluated on data drawn from distributions different from those seen during training~\cite{in-the-wild}. While variability across generators~\cite{asvspoof5,mlaad}, languages~\cite{mlaad}, and codecs~\cite{codecfake,codecfake+} has been progressively incorporated into training datasets, emotive speech remains substantially underrepresented. To date, only two dedicated datasets explicitly address emotional deepfake detection. 

EmoFake~\cite{emofake} is built from Emotional Speech Database (ESD)~\cite{esd} and includes Chinese (Zh) and English (En) speech from 20 gender-balanced speakers (5 of each gender per language). Each speaker provides parallel utterances in 5 emotions: neutral, happy, angry, sad, and surprised. 
Synthetic samples are generated using seven open-source emotion voice conversion systems based on four frameworks~\cite{vaw-gan-evc,seq2seq-evc,cyclegan-evc,stargan-evc}, by converting a speaker’s original emotion to a target emotion. The dataset is split into train, development, and test sets with disjoint speaker pairs and conversion methods, enabling evaluation under unseen speaker–emotion–conversion conditions. In total, EmoFake contains 72{,}800 generated and 35{,}000 bona fide samples.

% Fake samples are generated using seven open-source emotion voice conversion systems based on four frameworks~\cite{vaw-gan-evc,seq2seq-evc,cyclegan-evc,stargan-evc}. %, namely VAW-GAN-CWT2~\cite{}, DeepEST3~\cite{}, Seq2Seq-EVC4~\cite{}, CycleGAN-EVC5~\cite{}, CycleTransGAN6~\cite{}, EmoCycleGAN7~\cite{}, and StarGAN-EVC~\cite{}.
% These systems generate spoofed samples by converting the original speaker’s emotion into a different target emotion.  The dataset is partitioned into training, development, and test subsets consisting of three, one, and one male and female speaker pair, respectively. For each speaker pair, one source emotion from ESD is selected as bona fide samples, while the remaining four emotions serve as target emotions for generating emotion-styled deepfakes. Conversion methods are also split across subsets: two methods are assigned to training and development, whereas the remaining systems are reserved for testing. This design enables evaluation under unseen speaker–emotion–conversion conditions. In total, EmoFake contains 72{,}800 fake and 35{,}000 bona fide samples.

EmoSpoof-TTS~\cite{emo-spoof-tts} is generated using three zero-shot TTS models: StyleTTS2~\cite{style-tts-2}, F5-TTS~\cite{f5-tts}, and CosyVoice~\cite{cosyvoice}, conditioned on emotional reference recordings from ESD. 
It uses 10 English speakers from ESD (gender-balanced) and covers four emotions (excluding Surprised). As the original work does not define explicit train/dev/test splits, we follow their generator and speaker configuration, varying speaker splits with different random seeds. Each TTS model is conditioned on 50 of the 350 samples per speaker–emotion pair. In total, EmoSpoof-TTS comprises of 36{,}000 generated and 12{,}000 bona fide utterances from ESD.

% The dataset uses 10 out of the 20 ESD speakers (only English language subset included), with balanced gender distribution, and covers four emotion categories, excluding ``Surprised.'' The original work does not explicitly specify train, development, and test dataset splits, providing only the generators and the number of speakers selected for each subset; we followed this configuration, altering speaker splits with different random seeds used during training. Each TTS model is conditioned on 50 out of 350 samples available for each speaker–emotion pair. In total, EmoSpoof-TTS comprises 36{,}000 fake and 12{,}000 bona fide utterances from ESD. \\

Existing work on emotional deepfake detection can be categorized into two groups: \textit{(i)} standard speech deepfake detection architectures and \textit{(ii)} emotion-specific approaches. The EmoFake paper~\cite{emofake} reports baseline results using common anti-spoofing models, including LCNN~\cite{lcnn}, RawNet2~\cite{rawnet-2}, SENet~\cite{senet}, ResNet34~\cite{resnet}, and AASIST~\cite{aasist}. 

Results reported in~\cite{emofake, emo-spoof-tts} demonstrate that standard DFD models underperform on emotionally enriched datasets, highlighting the need for emotion-aware architectures. In~\cite{phukan-emodf}, the authors propose THAMA, a feature fusion architecture evaluated on the EmoFake. THAMA combines representations extracted from two audio foundation models, either speech-based encoders such as Wav2Vec~2.0~\cite{wav2vec2} or UniSpeech-SAT~\cite{unispeech-sat} and music-oriented models such as MERT~\cite{mert}, and aligns them via lightweight convolutional projections and then fuses them using a Tucker–Hadamard interaction module before classification.

The authors of EmoSpoof-TTS~\cite{emo-spoof-tts} introduced the Gated Ensemble Method (GEM). A pre-trained RawNet2~\cite{rawnet-2} is first trained on the complete EmoSpoof-TTS dataset, then fine-tuned separately on each of the four emotion-specific subsets, resulting in a collection of specialized detectors. During inference, a speech emotion recognition network estimates emotion posteriors, which softly weight the outputs of the emotion-specific detectors to produce the final spoofing decision.

% Self-supervised learning (SSL) models, trained on large-scale and diverse speech datasets, have been shown to produce highly transferable representations for tasks such as speech deepfake detection. Consequently, most contemporary DFD systems rely on SSL-based speech encoders, including Wav2Vec and its variants (e.g., Wav2Vec2.0~\cite{}, XLSR~\cite{}, Wav2Vec-BERT~\cite{}), as well as Whisper-based feature representations~\cite{whisper-features}. Recent studies further demonstrate that combining multiple representation spaces can significantly improve robustness and generalization in speech deepfake detection, particularly under unseen attack conditions~\cite{attack-agnostic-dataset}. 

\section{Proposed Method}

% Standard deepfake detection (DFD) methods often underperform in the context of
% emotional speech deepfake detection, as they are primarily designed and trained
% on emotionally neutral or weakly expressive data~\cite{emo-spoof-tts}. This limitation motivates the development of detection approaches that are explicitly tailored to operate on
% emotionally enriched audio.

Building on the observation that standard deepfake detection methods underperform on emotionally-enriched deepfakes, we investigate the integration of emotionally-focused embeddings alongside widely adopted speech self-supervised representations to capture emotion-specific artifacts that may be overlooked by general-purpose speech encoders. This design choice is further supported by findings from related domains, such as singing-voice and music-related detection tasks, where domain-specific embeddings consistently outperform generic speech representations, highlighting the importance of task- and use-case-aware feature selection. Differently from THAMA~\cite{phukan-emodf}, we enrich embeddings with task-related information, adding emotional features instead of music foundation model features.  
We formulate emotional information as contextual information. Let
$z_{\mathrm{dfd}} = f_{\mathrm{dfd}}(x)$ denote a representation extracted by a speech deepfake detection front-end and
$z_{\mathrm{emo}} = f_{\mathrm{emo}}(x)$ an emotion-sensitive
representation of the same utterance. EmoDFuse learns a decision function of the form
\[
\hat{y} = g\!\left(z_{\mathrm{dfd}}, z_{\mathrm{emo}}\right),
\]
instead of $z_{\mathrm{dfd}}$ alone. 

Importantly, the proposed approach does not require explicit emotion annotations, avoiding the additional cost and complexity associated with collecting already scarce labeled emotional datasets. In contrast to prior emotion-aware ensemble-based methods such as GEM~\cite{emo-spoof-tts}, our framework relies on a single training stage on emotional deepfake data and eliminates the need for both classifier ensembles and its weighting using the additional emotion recognition models. The emotional encoder provides a representation of the expressive acoustic context in which spoofing evidence should be interpreted, hence introducing new emotions does not cancel-out its effect. Note that EmoDFuse does not assume that different emotions require different detectors, but assumes that the decision boundary between bona fide and synthetic speech can be conditioned on continuous emotion-sensitive information. The classifier can therefore learn, for example, that a degree of prosodic variation that is common in expressive speech should not necessarily be treated as evidence of synthesis. Our method leverages off-the-shelf pretrained encoders and restricts training to the classification head and, when applicable, the fusion layer, resulting in a simpler, more robust, and easier-to-maintain training pipeline. We utilized pre-trained encoders because of the lack of emotive speech deepfake datasets; training the models on available data would substantially influence the quality of the models, as models tuned on a small dataset would simply not capture enough variability observed in the real world. Moreover, freezing the encoders reduced the computational cost of training, making the proposed approach more efficient to train and adapt to users' local environments. To measure this we tracked GPU power usage periodically in Watts, then numerically integrated it over time and converted to kWh. Freezing the encoders resulted in a 19.4\% reduction in training energy consumption (3.287 kWh vs. 4.076 kWh) on EmoSpoof-TTS, while the difference in total training time was only approximately 10 minutes. On EmoFake, the overall training required more time, which made the gap between fusion-only training and full-model training more noticeable. Training the entire model took an additional 13.5 hours and used 30.5\% more GPU energy (9.044 kWh vs. 13.012 kWh). These results indicate that encoder freezing can provide meaningful energy savings during model adaptation.

The architecture is presented in Fig.~\ref{fig:architecture}. We employ an emotional encoder, i.e., one pre-trained for speech emotion recognition with output of size $E$, and a speech SSL model pre-trained to detect speech deepfakes generating output of size $S$. Extracted audio features from both encoders are sent through a fusion module which is adjusted based on a fusion method. The speech embedding vector enriched with emotional information is then passed through a trainable classification head built from two fully connected layers of 128 neurons with a non-linear projection. The last layer outputs logits which are later transformed by a~sigmoid layer for binary classification. In the simplest configuration (concatenation fusion) the whole architecture holds 169,377 trainable parameters, whereas the more complex fusion methods, e.g. conditioned residual, rises the number of trainable parameters to 182k and the number increases to 582M during inference (in comparison to THAMA with between 5.5M and 10M trainable parameters~\cite{phukan-emodf}); The original GEM paper does not report the parameter count or release the source code. Nonetheless, since the system is built on RawNet2, we can approximate its size as roughly four times that of RawNet2, i.e., about 70.4M parameters. Inference time and the number of parameters is mainly dependent on the front-end encoders;while inference is still comparably costly, training EmoDFuse is reduced severely compared to other methods. For the wav2vec2.0-BERT-AASIST~\cite{w2v-bert,aasist} and emotion2vec~\cite{emotion2vec} configurations, inference was performed on a single NVIDIA Hopper (H100) GPU . The resulting real-time factors (RTF) were 0.004 for EmoSpoof-TTS and 0.008 for EmoFake, indicating that the models processed the audio approximately 250 and 125 times faster than real time, respectively.

% \begin{itemize}
%     \item our method does not need a annotations for the particular emotions in the dataset (which makes it even more expensive to gather already scarce datasets),
%     \item in contrary to EmoSpoofTTS we just perform a single finetuning on the emotional DF data, and not have to create an ensemble of methods + do not have to recognize emotions using emotion recognition to apply the weighting to the particular classifiers of the ensemble (like in GEM method).
%     \item our method is using of-the-shelf methods and we're conducting only the tuning of the classification head and of the fusion layer (in the case of the tunable layers).
% \end{itemize}
	
% Inference time:  2.0000 minutes and 32.1887 seconds			1.01 s / batch	0.016 s /sample	

\begin{table*}[t!]
  \caption{Performance evaluation of three commonly used audio DFDs. The results in terms of EER [\%] (lower is better) on standard, non-emotional DFD datasets are significantly better than the results on emotional DFD datasets (i.e. EmoSpoof-TTS and EmoFake (EF)). ITW denotes the In-The-Wild~\cite{in-the-wild} dataset. Columns with $\mathrm{\updownarrow}$ report EER with classification labels flipped.}
  \label{tab:standard}
  \centering
  \renewcommand{\arraystretch}{1.4}
  \begin{tabular}{p{3.5cm}ccccccccccc}
    \toprule
    \textbf{Model} 
    & \textbf{ASV19} 
    & \textbf{ASV5} 
    & \textbf{ITW}
    & \textbf{EmoSpoof-TTS} 
    & \textbf{EmoSpoof-TTS} $\mathrm{\updownarrow}$
    & \textbf{EF En} 
    & \textbf{EF En} $\mathrm{\updownarrow}$
    & \textbf{EF Zh}
    & \textbf{EF Zh} $\mathrm{\updownarrow}$\\
    \midrule
   wav2vec2.0-BERT-AASIST
    & 1.66
    & 44.26
    & 46.46
    & 89.60 
    & 10.41
    & 96.03
    & 48.83
    & 99.20
    & 56.94
    \\

    RawNet2+RawBoost
    & 10.02
    & 60.43
    & 54.02
    & 56.57
    & 42.93
    & 68.00
    & 32.11
    & 68.66
    & 31.37
    \\

    RawNet2
   
    & 9.17
    & 59.99
    & 47.29
    & 52.58
    & 47.56
    & 61.43
    & 61.43
    & 58.63
    & 41.91
    \\

    \bottomrule
  \end{tabular}
\end{table*}

\section{Experiments design}
We conducted our experiments on the two emotional deepfake datasets described in Section \ref{sec:relatedwork}: EmoSpoof-TTS and EmoFake. We applied an identical experimental design to each separate dataset, but we did not combine them.

We conducted experiments 10 times with different seeds and reported the average value and standard deviation to assess performance stability. Each experiment was run on a single NVIDIA Hopper (H100) GPU.
As encoders, we chose wav2vec2.0-BERT~\cite{w2v-bert} combined with AASIST~\cite{aasist} pretrained on ASV19 for deepfake embeddings and emotion2vec~\cite{emotion2vec} for emotional representations. The front-ends remained frozen. Audio samples were preprocessed according to the requirements of the front ends, i.e., converted to a single channel, resampled to 16 kHz. Additionally, the duration of the audios was trimmed to 4 seconds. We performed augmentation with RawBoost~\cite{tak2021rawboost}, applying linear and non-linear convolutive noise, impulsive signal-dependent additive noise, and stationary signal-independent additive noise. Augmentation was applied on-the-fly with probability of 20\%. The system was trained for 50 epochs using binary cross-entropy loss function, batch size of 64, and Adam optimizer with weight decay of 1e-3. Learning rate was changed during training with cosine annealing with the starting value of 1e-5. We set dropout probability to 30\%. Code base for this paper is available in a Github repository\footnote{\url{https://github.com/mgraves236/deepfake-emotion}}.

\section{Results}

\subsection{Standard detectors performance}
To assess whether emotion-conditioned deepfake detection is intrinsically harder than standard (non-emotional) DF detection, we evaluated three ASVspoof~2019--pretrained front-ends on the emotional datasets (EmoSpoof-TTS, EmoFake) and, to control for generic out-of-domain effects, on two non-emotional benchmarks (ASV5, In-The-Wild). The results are summarized in Table~\ref{tab:standard}.

% Wav2vec-BERT-Aasist receives a major decline on emotional datasets, raising from averaged EER of 30.79\% on standard datasets to 94.94\%. RawNet2 fine-tuned with RawBoost augmentation is more robust on emotional data than wav2vec-BERT-Aasist, however there is still a big drop in performance (average on standard data 41.49\%, average on emotional data 64.41\%). A slightly smaller decline in effectiveness was noted in RawNet2, with averages of 38.83\% and 57.55\% for standard and emotional deepfake detection, respectively. 
Wav2vec2.0-BERT-AASIST exhibits a pronounced performance degradation on emotive speech datasets, with the average EER increasing from 30.79\% on standard datasets to 94.94\%. RawNet2 fine-tuned using RawBoost augmentation demonstrates greater robustness to emotional variability compared to wav2vec2.0-BERT-AASIST; nevertheless, a substantial decline is still observed, with the average EER rising from 41.49\% on standard data to 64.41\% on emotional data. A comparatively smaller reduction in performance is noted for RawNet2 without augmentation, where the average EER increases from 38.83\% to 57.55\% when transitioning from standard to emotional deepfake detection scenarios.

The high EER values (i.e. EER $>50\%$) are caused by score polarity mismatch. Scores are anti-correlated with the target label rather than indicating poor discrimination. After aligning score direction so that higher scores indicate bona fide speech, the EER on EmoSpoof-TTS drops to 10.41\% with wav2vec2.0-BERT-AASIST (c.f. Tab.~\ref{tab:standard} columns denoted with $\mathrm{\updownarrow}$), confirming separability. Other detectors score 42.93\% and 47.56\%, which is a standard out-of-domain increase. The same follows on the EmoFake dataset. However, the main task is not to separate two classes but properly attribute bona fide samples and deepfake samples, in which case label-flipping is not the solution.
This behavior is dataset dependent and indicates that embeddings capture dataset specific cues rather than a stable notion of spoofness. This inconsistency is critical for deployment because a fixed decision rule may not generalize across domains, especially if models are trained on neutral speech.

Polarity shifting is not a general remedy when the system correlates positively on some samples and negatively on others. In real-life testing, we cannot attribute the 'correct polarity' for the samples. In such cases, capping EER can yield better results on separate test sets while the combined system remains ineffective; we cannot simply negate the answers of the model, as for other subsets, and in-the-wild samples that we get to test, this might hinder the efficacy.

\subsection{EmoSpoof-TTS}
% The results for EmoSpoof-TTS dataset are presented in Table~\ref{tab:emospooftts}. We tested multiple fusion methods. None is treated as a baseline, i.e. we trained the classification head (c.f. Fig.~\ref{fig:architecture}) only on speaker SSL embeddings.
As a baseline we simply use only the SSL speech representations without emotional embeddings; this is denoted \textit{None} in Tab.~\ref{tab:emospooftts}.
Concatenation concatenates two embedding vectors. Summation summed them, while weighted summation performs weighted summation with an arbitrary parameter  \(\alpha\). Co-attention used speaker features as queries and emotional embeddings as key and value. FiLM~\cite{Perez2017FiLMVR} modulated speaker SSL embeddings based on emotional features. Gating fusion applies feature-wise gating to concatenated speaker and emotional embeddings. Conditioned residual uses a gated residual mechanism where concatenated embeddings are nonlinearly transformed and added back to the primary embedding under a learned gate. Checkpoint ensembles combined models from the 30th, 40th, and 50th epoch using a weighted average, giving higher weight to later epochs. Concatenation 4th layer follows the same fusion strategy as concatenation, but this time the speaker SSL embeddings were extracted after 4th layer of the wav2vec2.0 front-end, as it was shown that this intermediate layer achieves the best results for source-tracing~\cite{stan_interspeech25}. 

The baseline system (None) achieved an EER of 9.16\%. Some proposed fusions improved upon this baseline, while others degraded performance. The best result was obtained with concatenation (8.27\%), corresponding to a 9.71\% relative improvement and nearly 1\% absolute EER reduction. Other strong variants included checkpoint ensemble EMA w/ concatenation (8.32\%), gating (8.51\%), summation (8.57\%), and checkpoint ensemble EMA w/ gating (8.67\%). Gating achieved competitive performance with the lowest standard deviation, and ensemble methods provided marginal gains over their single-model counterparts. Summation with a trainable parameter $\alpha$ collapsed to rely solely on speaker SSL embeddings, yielding 9.16\% EER, identical to the baseline. Co-attention also showed negligible improvement (10.03\%). The remaining methods substantially degraded performance: conditioned residual reached 13.54\%, FiLM 15.06\%, and concatenation using speaker representations from the 4th layer 19.73\%, the worst result among all tested fusions, indicating that incorporating lower-level features introduces noise or irrelevant information in this dataset.

\begin{table}[h]
  \caption{Evaluation on EmoSpoof-TTS testing dataset of EmoDFuse trained on EmoSpoof-TTS. The results are averaged over 10 runs presented as EER (AVG $\pm$ STD). Different fusion types were tested. The best result is presented in bold. Concatenation achieved the best results compared to other fusion methods.}
  \label{tab:emospooftts}
  \centering
  \renewcommand{\arraystretch}{1.4}
  \begin{tabular}{p{6cm}p{1.5cm}}
    \toprule
    \textbf{Fusion} & \textbf{EER [\%]}\\
    \midrule
    None & 9.16 $\pm$ 2.02  \\ 
    Concatenation & \textbf{8.27 $\pm$ 2.07}  \\ 
    Summation & 8.57 $\pm$ 2.05  \\ 
    Weighted summation & 9.16 $\pm$ 2.01   \\
    Co-attention & 10.03 $\pm$ 2.61    \\
    FiLM & 15.06 $\pm$ 3.67    \\ 
    Gating & 8.51 $\pm$ 1.91   \\ 
    Conditioned residual & 13.54 $\pm$ 2.36  \\ 
    Checkpoint ensemble EMA w/ concatenation & 8.32 $\pm$ 2.07   \\ 
    Checkpoint ensemble EMA w/ gating & 8.67 $\pm$ 2.12   \\ 
    Concatenation with 4th layer & 19.73$\pm$ 3.67   \\ 
    \bottomrule
  \end{tabular}
\end{table}

\begin{figure}[t]
\Description{The figure presents a bar plot of EERs per target emotion on EmoSpoof-TTS with concatenation fusion. For neutral the achieved EER is 8.11\%, for angry 7.28\%, for happy 9.13\%, and for sad 6.34\%.}
  \centering
  \includegraphics[scale=0.6]{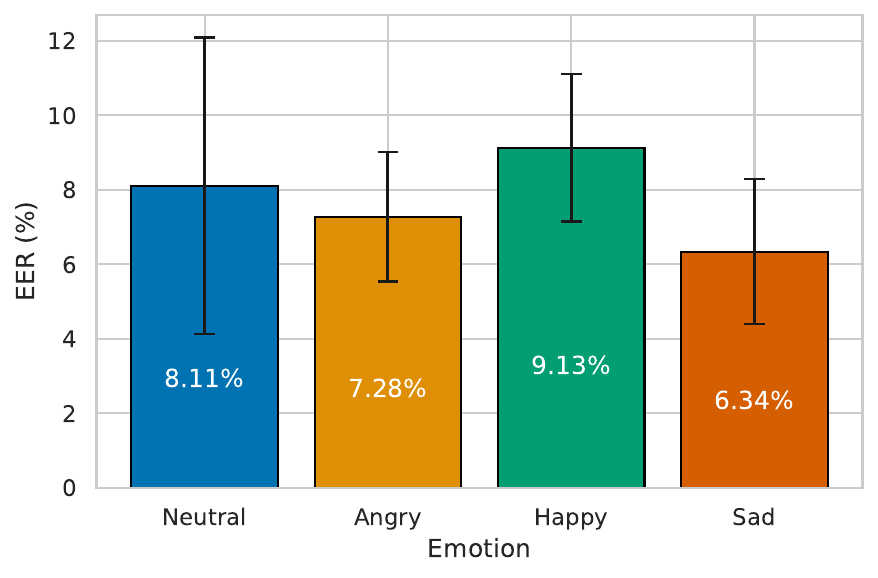}
  \caption{Partial EERs per target emotion on EmoSpoof-TTS testing dataset using concatenation fusion. The results were averaged over 10 runs and the error bars show standard deviation.}
  \label{fig:emospoof-emo}
\end{figure}

For the EmoSpoof-TTS dataset, straightforward concatenation emerged as the most effective and stable fusion method, likely because it retains the complete information from both embeddings, which is advantageous for small datasets with limited data. More complex fusion techniques failed to offer improvements and can, in some instances, substantially degrade performance. This behavior is consistent with a capacity–data mismatch in a small dataset, and our protocol introduces additional variability through randomized speaker splits, so a lightweight fusion may already capture the dominant complementary emotion cue and effectively saturate the attainable gains, whereas higher-capacity interactions are more sensitive to split-specific correlations and thus less stable.

For the best result using the concatenation fusion, we also analyzed the performance per target emotion, i.e. either the faked emotion for synthetic samples or the real emotion for bona fide recordings. The detailed bar plot is shown in Fig.~\ref{fig:emospoof-emo}. The dataset is evenly distributed across emotions, with 2,400 samples for each emotion. Interestingly, neutral samples were detected less accurately than sad and angry recordings, suggesting that the use of emotional embeddings indeed boosted the performance of classification of emotional samples, but it slightly aggravated the detection of neutral samples. Happiness rendered the speech audios to be less detectable than in case of other emotions and neutral state.

\subsection{EmoFake}
For EmoFake we limited the number of experiments as the dataset was significantly larger. We evaluated four types of fusions, including the top 3 fusion methods from previous experiments: concatenation, checkpoint ensemble EMA w/ concatenation, gating, and one additional method: co-attention. Results are listed in Tab.~\ref{tab:emofake_transposed}. 
As this dataset was bigger, more data was available to train the model, and thus we expected better generalization for more complex fusion methods. This was specifically true as co-attention exceeded previous research in three out of four training-testing language scenarios, excluding English to English (cross-lingual or mono-lingual data was used for training and testing).

In mono-lingual settings, co-attention achieved the lowest EER for En\(\rightarrow\)En scenario of 1.59\%. Concatenation (3.38\%), gating (3.16\%), and checkpoint ensemble EMA w/ concatenation (3.40\%) perform significantly worse. For Zh\(\rightarrow\)Zh, co-attention was clearly superior (0.53\%), while gating (0.70\%), concatenation (0.82\%) and checkpoint ensemble EMA w/ concatenation (0.82\%). 

The cross-lingual En\(\rightarrow\)Zh setting was the only one where co-attention wasn't the best option; what's more, it was performing the worst (1.20\%). Simple concatenation was the best fusion in this case (0.61\%) with gating (0.62\%) and ensemble (0.62\%) being strong alternatives. 
The Zh\(\rightarrow\)En scenario was the most challenging, as inferred from the highest error rates. Co-attention provided the highest improvement (2.52\%), while other fusion types were substantially worse (gating 3.86\%, concatenation 4.01\%, ensemble 4.11\%). 

Co-attention was the strongest method, suggesting that EmoFake, compared to EmoSpoof-TTS, benefited from a more expressive fusion mechanism. Moreover, cross-lingual transfer was asymmetric (En\(\rightarrow\)Zh outperformed Zh\(\rightarrow\)En). The very low variance across runs indicates that the improvements were reliable and statistically meaningful.

\begin{figure*}[t]
\Description{The figure presents a bar plot of EERs per target emotion on EmoFake with co-attention fusion. In the English to English scenario for neutral the achieved EER is 0.29\%, for angry 0.5\%, for happy 1.26\%, and for surprise 3.68\%. In the English to Chinese scenario for neutral the achieved EER is 0.46\%, for angry 1.06\%, for happy 1.43\%, and for surprise 0.29\%. In the Chinese to Chinese scenario for neutral the achieved EER is 0.21\%, for angry 0.71\%, for happy 0.86\%, and for surprise 0.29\%. In the Chinese to English scenario for neutral the achieved EER is 0.29\%, for angry 0.86\%, for happy 2.16\%, and for surprise 5.63\%.}
  \centering
  \includegraphics[scale=0.6]{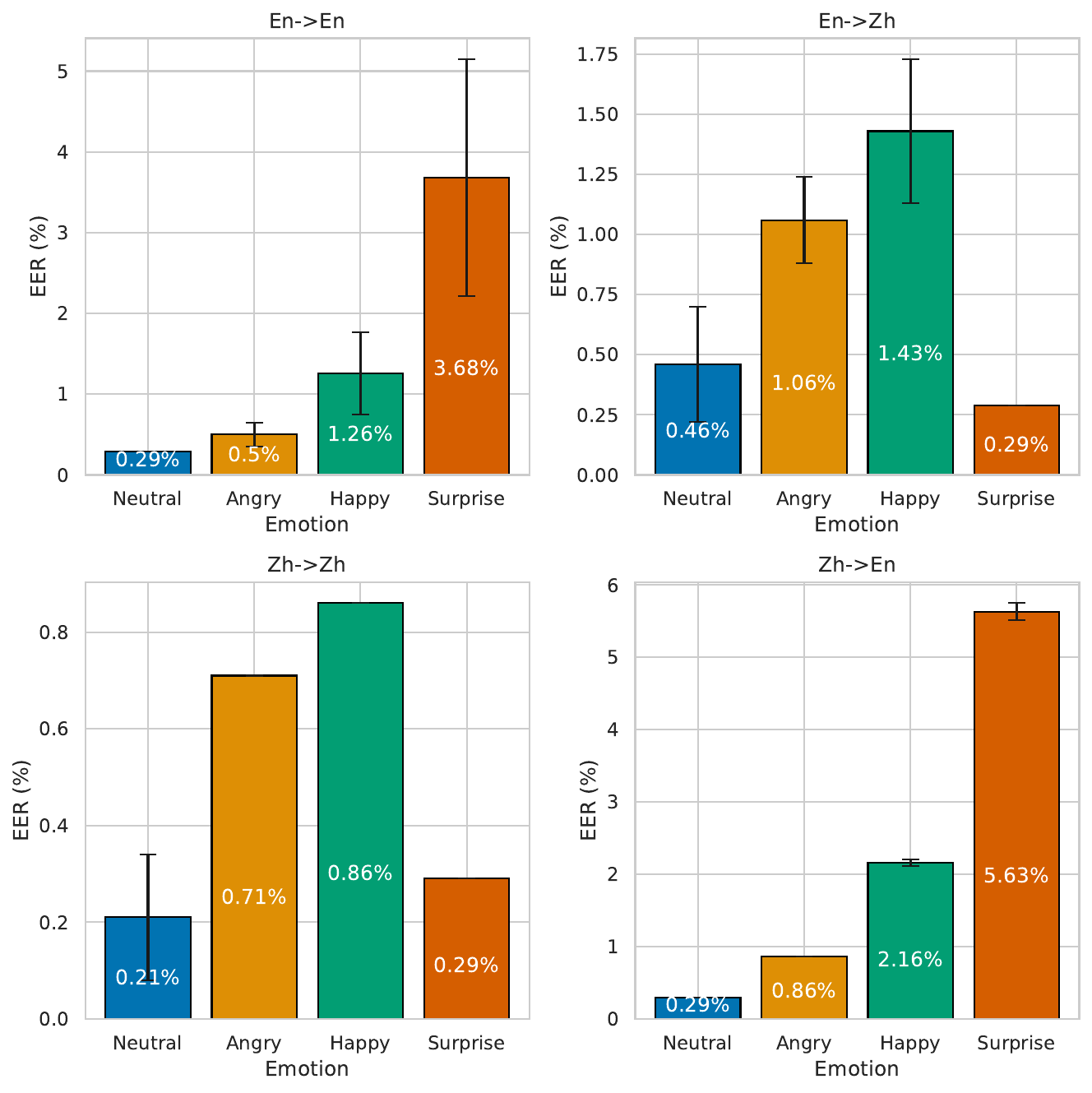}
  \caption{Partial EERs per target emotion on EmoFake testing datasets using co-attention fusion. The results were averaged over 10 runs and the error bars show standard deviation.}
  \label{fig:emofake-emo}
\end{figure*}

Fig.~\ref{fig:emofake-emo} presents EERs per target emotion in the testing dataset as produced by co-attention fusion. Each emotional category is illustrated by 3,500 individual samples. It was observed that the neutral emotion is the most recognizable emotion in terms of spoofing. Interestingly, the other emotions are recognized with different performance depending on the language. In the English testing dataset, the worst performing emotion was surprise, whereas in Chinese, it was happiness. This suggests that emotional detectability is not universal across all languages.

Comparing the performance on the English dataset to EmoSpoof-TTS, excluding surprise, samples with happy speech degraded performance the most in both datasets. Conversely, excluding sadness (EmoFake does not include this emotion in the testing dataset), neutral is the most detectable emotion.

\begin{table*}[h]
  \caption{Evaluation on Emofake testing dataset of EmoDFuse trained on EmoFake language subsets. The results are averaged over 10 runs presented as EER (AVG $\pm$ STD). Different fusion types were tested. The best result is presented in bold. Results are provided in percentages. Co-attention achieved the best results compared to other fusion methods.}
  \label{tab:emofake_transposed}
  \centering
  \renewcommand{\arraystretch}{1.4}
  \begin{tabular}{p{1.8cm}cccc}
    \toprule
    \textbf{Train $\rightarrow$ Test} 
    & \textbf{Concatenation} 
    & \textbf{Co-attention} 
    & \textbf{Gating} 
    & \textbf{Checkpoint ensemble EMA w/ Concat} \\
    \midrule
    En $\rightarrow$ En
    & 3.38$\pm$ 0.025
    & \textbf{1.59$\pm$ 0.030}
    & 3.16$\pm$ 0.034 
    & 3.40$\pm$ 0.017 \\

    En $\rightarrow$ Zh
    & \textbf{0.61$\pm$ 0.021 }
    & 1.20$\pm$ 0.013 
    & 0.62$\pm$ 0.009 
    & 0.62$\pm$ 0.020 \\

    Zh $\rightarrow$ Zh 
    & 0.82$\pm$ 0.013
    & \textbf{0.53$\pm$ 0.024 }
    & 0.70$\pm$ 0.014 
    & 0.87$\pm$ 0.062 \\

    Zh $\rightarrow$ En 
    & 4.01$\pm$ 0.016 
    & \textbf{2.52$\pm$ 0.018}
    & 3.86$\pm$ 0.020 
    & 4.11$\pm$ 0.064 \\

    \bottomrule
  \end{tabular}
\end{table*}

\subsection{Comparison with previous work}
To assess our results, we compared EmoDFuse performance with previous work as reported in Section~\ref{sec:relatedwork}. Table~\ref{tab:comparison} presents the achieved EERs by model and dataset. 
Although our method does not consistently achieve the lowest EER across all datasets, it provides competitive performance while being substantially more computationally efficient than previous approaches.

EmoDFuse surpasses THAMA on Emofake Zh $\rightarrow$ Zh relatively by 48.54\%. Furthermore, EmoDFuse enhanced results in the cross-lingual En $\rightarrow$ Zh and Zh $\rightarrow$ En settings relatively by 60.13\% and 40.14\%, accordingly.

On the EmoFake En $\rightarrow$ En and EmoSpoof-TTS datasets, our method does not outperform the strongest results. However, these comparisons should be interpreted in light of the substantially lower computational complexity of EmoDFuse. Unlike previous approaches, THAMA and GEM, our model is low in computational power needed for training (5.5M of parameters for THAMA vs. 70.4M of parameters for GEM vs. 169,377 parameters for EmoDFuse) and requires considerably less training time and computational resources,making it more practical for deployment in real-world applications where detectors must be constantly trained to detect speech synthesized by newer and newer models. Other notable benefits of EmoDFuse include its ability to generalize to out-of-domain samples (c.f. section ~\ref{sec:scalability}), including unseen emotions not present in the training dataset, as well as its strong cross-lingual performance (En $\rightarrow$ Zh, Zh $\rightarrow$ En). This latter property is especially crucial given that most DFD systems are predominantly trained on English datasets. Most noteworthy, EmoDFuse outperforms earlier approaches on more complex datasets that include a larger number of emotions. Specifically, it achieves better results on EmoFake, which contains 5 emotions, than on EmoSpoof-TTS, which is less diverse with only 4 emotions.

These results indicate that EmoDFuse offers an attractive balance between detection performance and training computational efficiency. While sacrificing marginal performance efficiency on some datasets, it achieves competitive EER with significantly reduced training requirements. Such a trade-off is particularly valuable for resource-constrained environments and applications requiring rapid model development.

\begin{table}[h]
  \caption{Comparison of previous work EER with EmoDFuse. The best result is presented in bold. Results are provided in percentages. For EmoSpoof-TTS, we present results using concatenation-based fusion, while for EmoFake we employ co-attention.}
  \label{tab:comparison}
  \centering
  \renewcommand{\arraystretch}{1.4}
  \begin{tabular}{p{2.4cm}ccc}
    \toprule
    \textbf{Dataset} 
    & \textbf{THAMA~\cite{phukan-emodf}} 
    & \textbf{GEM~\cite{emo-spoof-tts}} 
    & \textbf{Ours}\\
    \midrule

    EmoSpoof-TTS
    & --
    & \textbf{5.33}
    & 8.27 $\pm$ 2.07\\

    EmoFake En $\rightarrow$ En
    & \textbf{0.89}
    & --
    & 1.59 $\pm$  0.030\\

    EmoFake En $\rightarrow$ Zh
    & 3.01
    & --
    & \textbf{1.20 $\pm$ 0.013}\\

     EmoFake Zh $\rightarrow$ Zh
    & 1.03
    & -- 
    & \textbf{0.53 $\pm$ 0.024}\\
    
    EmoFake Zh $\rightarrow$ En
    &  4.21
    & --
    &  \textbf{2.52 $\pm$ 0.18}\\

    \bottomrule
  \end{tabular}
\end{table}

% Wav2Vec-BERT~\cite{w2v-bert} 
% AASIST~\cite{aasist}
% Enhancing In-Domain and Out-Domain EmoFake Detection via Cooperative Multilingual Speech Foundation Models~\cite{phukan-emodf}
% EmoFake~\cite{emofake}

\subsection{Scalability of emotion classes}
\label{sec:scalability}
To evaluate scalability, we trained EmoDFuse on EmoSpoof-TTS and tested it on an extended testing set that additionally included bona fide emotive speech from CREMA-D~\cite{6849440} (6 emotions: happy, sad, anger, fear, disgust, and neutral), introducing unseen emotions without retraining or modifying the architecture. 

The model achieved an EER of 24.08\% ($\pm$ 2.07\%), demonstrating that a single trained EmoDFuse model can handle expanded emotional distributions without task-specific adaptation. Although performance degrades due to domain shift, the results show that EmoDFuse scales to new emotions, requiring neither additional emotion-specific models nor retraining the classification head.

\subsection{Ablation Study}

We carried out a series of experiments to determine whether the components of our system are essential. The results are presented in Table~\ref{tab:ablation}. 

First, we analyzed whether adding emotional embeddings is informative or not. To do that, we removed the emotional embedding and the fusion module,leaving only the encoder and the classification head. On EmoSpoof-TTS the resulting EER was 9.38\% which is almost an 12\% drop in comparison to when the fusion of spoofing and emotional information is present (8.27\%). Removing the spoofing embedding was, as expected, more detrimental, dropping the performance to 23.49\% suggesting that emotional embeddings alone are not descriptive enough to unveil synthetic artifacts. 

The same trend holds on the EmoFake dataset. Classification based only on DFD embeddings was not as effective as using auxiliary emotional information (En $\rightarrow$ En 3.91\% vs. 1.59\%, En $\rightarrow$ Zh 0.86\% vs. 0.61\%, Zh $\rightarrow$ Zh 0.89\% vs. 0.53\%, Zh $\rightarrow$ En 4.09\% vs. 2.52\%). Using only the emotional embedding pulled the performance down to 8.84\%, 9.58\%, 9.21\% and 17.95\% in En $\rightarrow$ En, En $\rightarrow$ Zh, Zh $\rightarrow$ Zh, Zh $\rightarrow$ En scenarios, accordingly.

This experiment confirmed that our framework of fusing DFD and emotional embeddings is beneficial to performance of spoofing detection performance. Neither representation is sufficient by itself; the gain comes from their combination and they complement each other with useful information.

Next, we exchanged the DFD encoder (wav2vec.2-BERT-AASIST) to WavLM~\cite{f61ca9e87ae84981917523d6e34e0bca} and kept the same emotional encoder (emotion2vec). All training hyperparameters and dataset splits are as in the previous experiments. We used the WavLM weights shared on HuggingFace\footnote{https://huggingface.co/microsoft/wavlm-base-plus} and froze the encoder. The model was not fine-tuned for spoofing detection. The rest of the protocol follows the previous recipe, i.e. we trained a fusion module on each of the datasets separately. We chose the best performing fusion method for each dataset: for EmoSpoof-TTS, concatenation; and for EmoFake, co-attention. The results are presented in the Tab.~\ref{tab:ablation} in the column WavLM + emotion2vec.
On EmoSpoof-TTS EER dropped to 16.59\%. For EmoFake, a degradation in performance was also observed; the EER rose to 3.92\% in the En $\rightarrow$ En condition, 6.50\% in En $\rightarrow$ Zh, 4.46\% in Zh $\rightarrow$ Zh, and 15.51\% in Zh $\rightarrow$ En. This indicates that a fine-tuned wav2vec2.0-BERT-AASIST model is a more suitable choice for the DFD front end and simply pairing the emotion encoder with a different, non-fine-tuned for deepfake detection speech front-end does not reproduce the performance of our selected DFD front-end.

The final experiment validated the design of the classification head. Initially, the fully connected layers were configured as follows: the first layer took as input the output dimension of the DFD encoder and mapped it to 128 neurons, while the second layer received the 128-dimensional input and produced a single scalar value used for classification. We changed the size from 128 to 64, lowering the capacity of the classification head to reduce overfitting. Tab.~\ref{tab:ablation} lists the resulting EERs in the column Smaller classifier. The differences are not drastic; however, the layers with more neurons performed better. On EmoSpoof-TTS, the performance dropped by more than 1\%, achieving an EER of 9.30\%. Tests on EmoFake gave the following results: 1.95\%, 1.01\%, 0.59\%, 2.55\% for the  En $\rightarrow$ En tests, En $\rightarrow$ Zh, Zh $\rightarrow$ Zh, Zh $\rightarrow$ En, accordingly. The biggest drop in comparison to our proposed framework in the En $\rightarrow$ Zh tests, coming up to 0.4 percentage points. This supports our choice of using layers with more neurons.

\begin{table*}[t]
  \caption{Ablation study results in terms of EER across all testing datasets averaged over 10 runs presented as (AVG $\pm$ STD). Results are provided in percentages. The \textit{Only DFD emb} column reports results without embedding fusion, using only the spoofing embedding. Correspondingly, \textit{Only emo emb} shows results when solely the emotion embedding is used. The \textit{WavLM + emotion2vec} column presents results where the WavLM DFD frontend replaces the wav2vec2.0-BERT-AASIST frontend. The final column, \textit{Smaller classifier}, investigates a model variant with reduced-size fully connected layers in the classifier.}
  \label{tab:ablation}
  \centering
  \renewcommand{\arraystretch}{1.4}
  \begin{tabular}{p{3cm}cccc}
    \toprule
    \textbf{Dataset}
    & \textbf{Only DFD emb} 
    & \textbf{Only emo emb} 
    & \textbf{WavLM + emotion2vec}
    & \textbf{Smaller classifier}\\
    \midrule
    EmoSpoof-TTS
    & 9.16 $\pm$ 2.02 
    & 23.49 $\pm$ 2.60
    & 16.59 $\pm$ 2.21
    & 9.30 $\pm$ 1.97\\

    EmoFake En $\rightarrow$ En
    & 3.91 $\pm$ 0.012
    & 8.84 $\pm$ 3.20
    & 3.92 $\pm$ 0.03
    & 1.95 $\pm$ 0.41 \\  

    EmoFake En $\rightarrow$ Zh
    & 0.86 $\pm$ 0.00
    & 9.58 $\pm$ 0.13
    & 6.50 $\pm$ 1.13
    & 1.01 $\pm$ 0.28\\   

    EmoFake Zh $\rightarrow$ Zh
    & 0.89 $\pm$ 0.00
    & 9.21  $\pm$ 0.012
    & 4.46 $\pm$ 0.034
    & 0.59 $\pm$ 0.014 \\   

     EmoFake Zh $\rightarrow$ En
    & 4.09 $\pm$ 0.00
    & 17.95 $\pm$ 0.00
    & 15.51	$\pm$ 0.04
    & 2.55 $\pm$ 0.012\\   
    \bottomrule
  \end{tabular}
\end{table*}

\section{Summary}
We introduced EmoDFuse, a framework for emotive speech deepfake detection that leverages frozen SSL speech and emotional representations, training only a lightweight fusion layer and classifier to reduce computational cost. We showed that adding emotional features allows the system to properly adjust classification parameters to recognize real and synthetic prosodic features.Importantly, the model
does not require the emotion category to be known at training or inference
time as the emotion representation provides continuous contextual
information that the fusion module can use when evaluating spoofing
evidence.
We evaluated multiple fusion methods, exploring dataset size and cross-lingual effects. EmoDFuse outperforms THAMA (Zh$\rightarrow$Zh) by 48.54\% relative EER and exceeds previous baselines in cross-lingual settings. Although it falls behind GEM
 on EmoSpoof-TTS (8.27\% vs. 5.33\%), results are averaged over multiple runs ensuring stability, and the model is significantly more efficient, requiring a single scalable architecture for unlimited number of emotions.
% Despite its strong performance, EmoDFuse has several limitations. While it outperforms prior work on EmoFake, it underperforms GEM on EmoSpoof-TTS, indicating reduced robustness to zero-shot TTS-based emotional attacks. Moreover, evaluation is limited to two emotionally enriched datasets with scarce linguistic, speaker, and attack diversity, leaving generalization to real-world conditions uncertain. 
However, robustness to zero-shot TTS-based attacks remains limited, and evaluation is confined to two emotionally enriched datasets with restricted lingual, speaker, and attack diversity, leaving real-world generalization uncertain.
Future work will target improved adaptability while preserving efficiency, e.g. via lightweight fine-tuning such as partial layer unfreezing but also other approaches based on hierarchical centroids and subcentroids. Broader evaluation across more languages and real-world distortions is needed to better assess generalization. Finally, joint emotion–spoof modeling and multi-task learning may enable deeper feature integration.

\begin{acks}
This work has been partially funded by Department of Artificial Intelligence, Wrocław University of Science. Created using resources provided by Wroclaw Centre for Networking and Supercomputing (http://wcss.pl), grant no. 1768234235.
\end{acks}

\section*{Ethics and Privacy Statement}

Our work aims to improve the detection of synthetic emotive speech (deepfakes), which can help reduce harms such as impersonation, fraud, and misinformation. At the same time, publishing details of detection features may inform attackers seeking to evade future detectors; to mitigate this risk, we emphasize responsible use and recommend deployment with complementary safeguards.

We do not collect new user data and conduct experiments only on existing datasets; we follow the datasets’ licenses/terms of use and report aggregate results without attempting speaker identification or exposing personally identifiable information. We recognize that performance may vary across languages, speakers, and recording conditions; we therefore encourage practitioners to evaluate for bias and robustness before real-world use and to monitor for misuse and model drift.

\bibliographystyle{ACM-Reference-Format}
\bibliography{sample-base}

% \appendix

\end{document}